\documentclass{egpubl}
\preprint
\usepackage[T1]{fontenc}
\usepackage{dfadobe}
\usepackage{graphicx}
\usepackage{cite}
\usepackage{amsmath,float}
\ifdefined\pdfminorversion\pdfminorversion=7\fi
\ifdefined\pdfsuppressptexinfo\pdfsuppressptexinfo=15\fi
\usepackage[hidelinks]{hyperref}
\hypersetup{pdfsubject={Preprint}}
\title[Byte-Compressible Feature Grids for Neural Texture Compression]{Compressing the Compression: Byte-Compressible Feature Grids for Neural Texture Compression}
\author[Dongwei Ye et al.]{%
  Dongwei Ye\textsuperscript{1},
  Yixuan Tong\textsuperscript{2},
  Weitao Zhang\textsuperscript{1},
  Jie Guo\textsuperscript{1}\\
  \textsuperscript{1}Nanjing University\\
  \textsuperscript{2}Independent Researcher\\
  Dongwei Ye: \href{mailto:dongweiye@smail.nju.edu.cn}{\nolinkurl{dongweiye@smail.nju.edu.cn}}\quad
  Yixuan Tong: \href{mailto:3482948326@qq.com}{\nolinkurl{3482948326@qq.com}}\\
  Weitao Zhang: \href{mailto:502025330070@smail.nju.edu.cn}{\nolinkurl{502025330070@smail.nju.edu.cn}}\quad
  Jie Guo: \href{mailto:guojie@nju.edu.cn}{\nolinkurl{guojie@nju.edu.cn}}}

\begin{document}
\setlength{\titlespace}{-41pt}
\teaser{
\centering
    \includegraphics[page=1,width=0.96\textwidth]{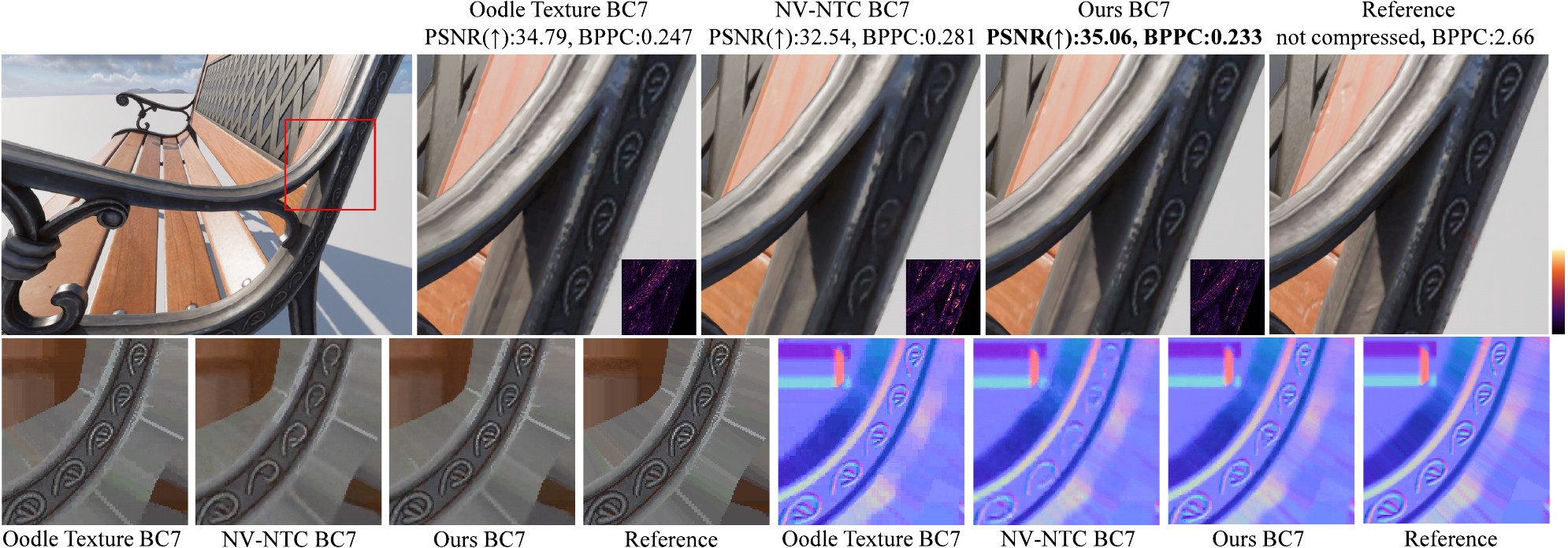}
    \caption{Rendered comparison of a textured bench using textures at the same 2K ($2048\times2048$) resolution.
    The top row enlarges the region marked in red, comparing Oodle Texture BC7, NV--NTC BC7, Ours BC7, and the reference from left to right; all textures except the reference are converted to BC7 before rendering.
    The values above each crop report its PSNR and the complete texture set's on-disk storage size, expressed in bits per pixel per channel (BPPC); the reference BPPC is that of the original textures after lossless Kraken compression.
    Our method achieves higher crop PSNR with a smaller storage footprint than both baselines.
    Inset error maps share a color scale; brighter colors indicate larger errors.
    The bottom row shows details of the two packed four-channel material textures in the same method order.}
    \label{fig:teaser}
}
\maketitle

\begin{abstract}
The growing number of high-resolution texture assets substantially increases game package sizes. Neural texture
compression (NTC) can be deployed in game engines in two main ways. The first samples and decodes neural textures for every texture lookup, but
neighboring GPU threads may access different texture-specific multilayer perceptrons (MLPs), markedly reducing performance. The second instead decodes complete textures into BCn as they enter the
texture-streaming system, thereby removing neural network inference from the frame-time-critical rendering path. However, existing NTC methods 
that adopt the latter approach outperform mature Oodle Texture--optimized BCn pipelines in on-disk compression only at
extremely high compression ratios, where reconstruction quality degrades considerably. To address this limitation, we introduce byte-compressible feature grids for 
neural texture compression, improving on-disk rate--distortion performance through general-purpose lossless compression. Compared with NV--NTC, our method extends 
the range of reconstruction quality over which neural compression outperforms the Oodle Texture baseline, without introducing neural inference into the rendering path. 
Specifically, our key contributions include: (1) an expanded multiresolution feature-grid hierarchy that adaptively captures high- and
low-frequency details in a physically based rendering (PBR) texture set; (2) weighted total-variation regularization that constrains feature-grid optimization in low-frequency regions and
makes the feature grids more amenable to general-purpose lossless compression methods such as Oodle Kraken; (3) an efficient pipeline for rapidly reconstructing complete BC7 textures; and (4)
comprehensive performance evaluations and ablation studies on PBR texture assets from a production game project and ambientCG.%
\end{abstract}

\section{Introduction}
\label{sec:introduction}

High-resolution material textures are essential to the visual fidelity of modern games. A single physically based material may contain
several correlated maps, such as base color, normal, roughness, metallic, and opacity, each accompanied by a complete mipmap chain~\cite{Williams1983Mipmaps}. As
asset counts and texture resolutions continue to grow, these data place increasing pressure on package size, download bandwidth, and
local storage. The BCn family remains the standard representation for runtime textures because it provides fixed-rate storage, random
access, filtering, and inexpensive hardware decoding~\cite{Microsoft2020BCn}. For distribution, rate--distortion-optimized encoders such as Oodle Texture~\cite{OodleTexture} shape
BCn output so that a general-purpose compressor such as Oodle Kraken~\cite{OodleKraken} can exploit its remaining redundancy. Although
this pipeline is mature and easy to deploy, its fixed block representation limits the compression ratios that can be achieved without
reducing texture resolution or introducing visible distortion.

Neural texture compression (NTC) offers a content-adaptive alternative. NVIDIA's Neural Texture Compression (NV--NTC)~\cite{Vaidyanathan2023NTC} jointly compresses
the channels and mip levels of a material into quantized multiresolution feature grids and a compact decoder, enabling random-access
reconstruction at low bitrates. Subsequent work has explored alternative feature representations, bitrate allocation, block encoding, and
decoder implementations~\cite{Farhadzadeh2024NGTC,Shi2025NBC,Fujieda2024NTBC,Zhuang2025DBC}. Despite this progress, two observations
motivate our work. First, BCF-style methods constrain learned feature grids to native BCn formats: the original BCF uses
BC6~\cite{Weinreich2024BCF}, whereas Belcour and Benyoub replace the BC6/BC7 representation with BC1 and accelerate its decoder using
cooperative-vector hardware~\cite{Belcour2025CoopVec}. Although these methods use hardware-compatible feature formats, their reported 
reconstruction quality does not exceed that of NV--NTC at matched compression ratios. Second, the other extensions likewise report reconstruction 
quality broadly comparable to that of NV--NTC at similar bitrates, but these comparisons use their own reimplementations of NV--NTC
rather than the official implementation. Improving the rate--distortion frontier, rather than only changing the feature format
or accelerating inference, therefore remains an important open problem.

Most random-access NTC systems, however, evaluate a material-specific multilayer perceptron for every texture query. This inference lies
directly on the rendering-critical path and can become costly when shading a large number of pixels. Moreover, neighboring GPU lanes may
request different materials and therefore different decoder weights, causing thread divergence and poor utilization of matrix hardware.
Recent shared-decoder methods reduce this divergence by grouping textures~\cite{Matai2026ThreadEfficient}, but the resulting performance
still depends on scene composition, grouping quality, and specialized runtime support. These constraints complicate adoption in existing
production renderers, where predictable frame time and compatibility with standard texture-sampling hardware are paramount.

An alternative deployment model performs neural reconstruction when a texture is loaded or streamed and stores the result as a 
conventional BCn texture in GPU memory. Neural Texture Block Compression~\cite{Fujieda2024NTBC}, for example, learns a compact representation 
from which BCn textures are reconstructed during texture loading, leaving material shaders unchanged. This design removes neural inference from 
rendering and makes its cost proportional to texture-streaming activity rather than to the number of shaded pixels. Its practical value,
however, depends on the on-disk rate--distortion tradeoff. For this deployment model to be useful, the learned representation must occupy
less on-disk storage than an Oodle Texture--optimized BCn baseline at comparable reconstruction quality, with both pipelines evaluated
after Oodle Kraken compression. Oodle Kraken is a general-purpose lossless compressor widely used in Unreal Engine 5 and other modern
game engines. Existing NTC configurations achieve this advantage primarily at aggressive compression settings, 
at which reconstruction quality degrades considerably.

We therefore introduce byte-compressible neural feature grids for streaming-time neural texture compression, designed to improve on-disk
rate--distortion performance while preserving the runtime behavior of conventional BC7 textures. Our method uses a finer hierarchy of feature-grid
resolutions to distribute representational capacity across the low- and high-frequency content of a texture set. We further apply total
variation regularization to the feature grids. In addition to promoting spatial coherence, this regularization exposes redundancy in
smooth regions and makes the learned grids more amenable to subsequent Kraken compression. Finally, a guided BC7 workflow stores BC7 metadata 
to enable fast BC7 encoding during streaming and efficient reconstruction of complete textures. Once loaded, the textures follow the standard
BC7 sampling path and incur no additional neural inference overhead during rendering.

Our main contributions are:
\begin{itemize}
    \item an expanded multiresolution feature-grid hierarchy that adaptively represents both low- and high-frequency texture details;
    \item a total-variation regularizer that improves the lossless compressibility of learned feature grids, particularly in smooth
    regions;
    \item a guided BC7 reconstruction workflow that combines compact on-disk storage with fast texture streaming and BC7 encoding;
    \item a comprehensive evaluation on texture assets from a production game project and ambientCG, including comparisons with an Oodle
    Texture--optimized baseline and ablations of the proposed components.
\end{itemize}

\section{Related Work}
\label{sec:relatedworks}

\subsection{Traditional Texture Compression}

Real-time texture compression must support independent local decoding, random access, mipmapping, and filtering at predictable cost. Block
truncation coding represents each block with compact endpoints and selectors~\cite{Delp1979BTC}; Color Cell Compression extends this idea to
full-color images~\cite{Campbell1986CCC}, while dedicated hardware demonstrates the value of simple random-access decoders~\cite{Knittel1996TextureHardware}.
S3TC adapts block coding to color textures and forms the basis of the BCn formats used by Direct3D and modern desktop GPUs
~\cite{Iourcha1999S3TC,Microsoft2020BCn}. BCn variants provide fixed-rate blocks for color, alpha, scalar maps, normals, HDR data, and
high-quality LDR color. Their efficient hardware decoding comes at the cost of limited low-bitrate efficiency because of fixed rates and
local coding. ASTC broadens the rate--distortion tradeoff with flexible block footprints~\cite{Nystad2012ASTC}; related HDR methods informed
BC6H~\cite{Munkberg2006HDRTC,Roimela2006HDRTC}, while mobile GPUs use PVRTC~\cite{Fenney2003PVRTC} and ETC1/ETC2
~\cite{Strom2005iPACKMAN,Strom2007ETC2}.

BC7 provides a representative example of this fixed-rate design. Each $4\times4$ low-dynamic-range color block is stored as a 128-bit
record. BC7 defines eight modes, and each mode specifies the number of subsets and the layout of its mode-specific fields, including
partition identifiers, endpoint precision, p-bits, and index bit depths. Some modes also include channel-rotation and separate
index-selection fields~\cite{Microsoft2020BCn}. At runtime, hardware reads these structural fields, reconstructs endpoint palettes by
interpolation, and uses the stored indices to decode each block independently. These mode-specific structural fields determine how the
remaining bits are interpreted and therefore provide the metadata used to guide our streaming-time BC7 reconstruction.

Runtime texture formats are often compressed again for package storage. Oodle Texture applies rate--distortion optimization to produce BCn
blocks that are easier for a downstream lossless compressor to encode~\cite{OodleTexture}; Oodle Kraken then compresses the BCn stream and
restores the GPU-ready representation during loading~\cite{OodleKraken}. This preserves the mature BCn runtime path and reduces package
size, but gains remain bounded by redundancy in the final BCn stream, motivating representations that exploit correlations across space,
mip levels, and material channels.

\begin{figure*}[t]
    \centering
    \includegraphics[width=\textwidth]{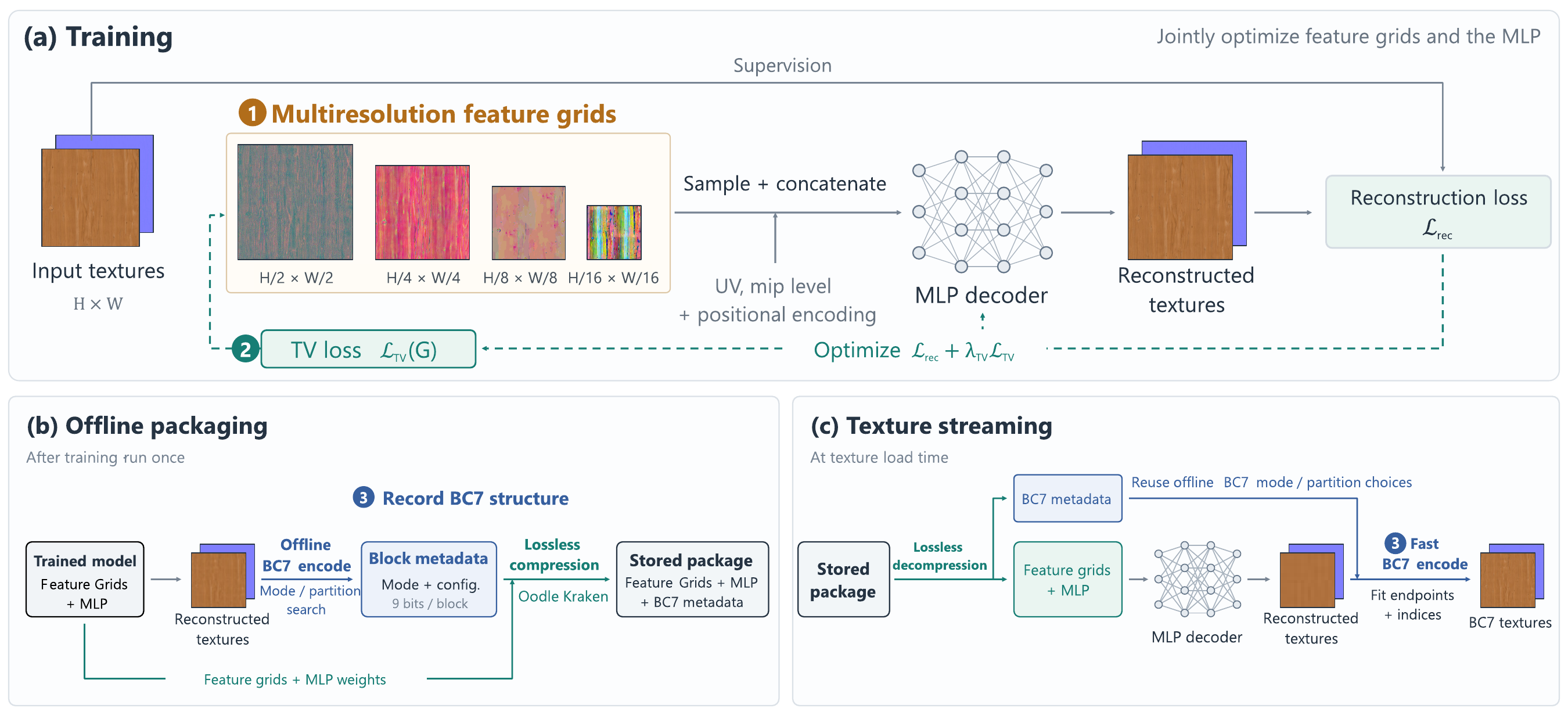}
    \caption{Overview of our method. (a) Multiresolution feature grids and an MLP decoder are jointly optimized with reconstruction and
    TV losses. (b) After training, an offline BC7 encoder extracts per-block metadata. The metadata is then losslessly byte-compressed and stored alongside the compressed neural representation.
    (c) During texture streaming, the neural decoder reconstructs the textures and the metadata guides fast BC7 encoding.}
    \label{fig:method-overview}
\end{figure*}

\subsection{Neural Texture Compression}

Neural texture compression stores a texture as a compact learned representation instead of storing all texels directly. During training,
small latent feature grids and a decoder are optimized so that features sampled at a texture coordinate reconstruct the material maps. The
grids and decoder parameters are then quantized and compressed for storage, and the decoder reconstructs the texture when it is needed.
Like learned image compression~\cite{Balle2017ImageCompression,Theis2017CompressiveAutoencoders,Balle2018Hyperprior}, this process balances
reconstruction fidelity against representation size through a rate--distortion objective.

NV--NTC~\cite{Vaidyanathan2023NTC} pioneered random-access neural compression of material texture sets, jointly encoding material
maps and mip chains in quantized multiresolution feature grids decoded by a compact MLP. Subsequent methods focus on reducing feature
storage: Ubisoft's neural materials~\cite{Weinreich2024BCF} train grids in BC6 format, while Intel's neural block texture
compression~\cite{Belcour2025CoopVec} uses lower-bitrate BC1 features and cooperative vectors for efficient decoding.
Differentiable Block Compression for Neural Texture~\cite{Zhuang2025DBC} likewise learns feature grids in BC formats, integrating
differentiable BC encoding and decoding into end-to-end training to minimize downstream reconstruction loss.
NBC~\cite{Shi2025NBC} instead assigns different quantization bit depths across feature-grid levels to improve compression ratios.

AMD's NTBC~\cite{Fujieda2024NTBC} focuses on directly reconstructing standard BC1 and BC4 textures, enabling neural decompression during
loading followed by conventional hardware sampling. This differs from storing latent features in BC formats and decoding them into texels
at rendering time. NGTC~\cite{Farhadzadeh2024NGTC} instead uses an asymmetric autoencoder for random-access texture compression.

Other approaches replace feature grids. COIN~\cite{Dupont2021COIN} represents an image through the quantized weights of a coordinate-based neural network, illustrating per-image compression with implicit representations. 
Implicit Neural Representation of Textures~\cite{Kwok2026INRTextures} investigates coordinate-based MLPs without learned feature grids,
including models that use Fourier positional encoding~\cite{Tancik2020FourierFeatures}. Image-GS~\cite{Zhang2025ImageGS} and Compact Representation of
Mipmapped SVBRDFs via Shared Gaussians~\cite{Zhang2026SharedGaussians} reconstruct textures using 2D Gaussian splatting; the latter shares
Gaussians across mip levels and material maps to further reduce storage.
Across the methods reviewed above, reported results do not establish a consistent quality advantage over NV--NTC at matched compression ratios;
cross-paper comparisons depend on evaluation settings and implementations, with NBC reporting low-bitrate gains over its own
reimplementation of NV--NTC~\cite{Shi2025NBC}.

Recent work also improves feature sampling, compression time, and runtime decoding. PEPS~\cite{Perez2026PEPS} uses sinusoidally projected
coordinates to sample learned feature grids, improving representation efficiency. Neural Texture Compression using
Hypernetworks~\cite{Belcour2026Hypernetworks} predicts latent features and MLP parameters with a shared hypernetwork to reduce
per-material optimization. Thread-Efficient Decoding for Neural Texture Compression~\cite{Matai2026ThreadEfficient} combines texture
clustering with shared MLP decoders to reduce GPU thread divergence. Our method focuses on regularizing multilevel feature grids for
downstream lossless compression and reconstructing complete BC7 textures at streaming time.

\subsection{Texture Super-Resolution}
\label{subsec:texture-super-resolution}

An alternative way to reduce texture package size is to store lower-resolution textures and reconstruct higher-resolution versions
through super-resolution when the assets are loaded or streamed. Zhou~\cite{Zhou2023NeuralUpsampling} presents a production example in
\emph{God of War: Ragnar\"ok}, using neural image upsampling to increase texture resolution on PS5 while keeping approximately the same
package size as the lower-resolution assets. The system integrates upsampling with BC7 output and emphasizes GPU optimization to keep
pace with texture streaming. This approach trades stored spatial detail for reconstruction work at runtime.

General image super-resolution methods such as SwinIR~\cite{Liang2021SwinIR} use learned image priors to reconstruct detail from
low-resolution inputs. Applying these methods to PBR textures requires accounting for the different meanings of material channels and
maintaining consistency across maps. MUJICA~\cite{Du2025MUJICA} adapts pretrained Swin-transformer-based super-resolution models using
cross-map attention to exchange information between material maps. PBR-SR~\cite{Chen2025PBRSR} instead combines pretrained 2D image
super-resolution priors with differentiable rendering and iterative texture optimization, enforcing consistency across views and with
the low-resolution PBR inputs. These works demonstrate the potential of material-aware super-resolution beyond independently upscaling
color images.

We do not adopt texture super-resolution in this work because of the trade-off between reconstruction cost and fidelity in our target
streaming pipeline. Runtime upsampling introduces additional GPU computation, while iterative refinement adds further processing cost.
Moreover, details inferred from low-resolution inputs need not reproduce the original high-resolution texture, and discrepancies between
material maps can affect the rendered appearance. We therefore prioritize a compact representation optimized against the original
texture set and a lightweight path to GPU-ready BC7 textures, rather than relying on super-resolution to recover discarded detail.

\section{Method}
\label{sec:method}

Our method builds on NV--NTC to improve on-disk compression, reconstruction quality, and decoding speed when reconstructing BC7 textures
during streaming. We introduce three improvements. First, we expand the neural feature grids into a multiresolution hierarchy, allowing
the network to adaptively distribute high- and low-frequency information across grids of different resolutions. Second, we apply weighted total
variation (TV) regularization to guide feature-grid optimization toward spatially coherent representations that can be further compressed
by general-purpose lossless byte compressors such as Oodle Kraken, improving the final on-disk compression ratio. Third,
we encode the neurally reconstructed textures into BC7 offline and retain structural metadata for each block. This metadata guides fast
BC7 encoding during texture streaming by avoiding repeated mode and partition searches. The complete pipeline is illustrated in
Fig.~\ref{fig:method-overview}.
Throughout this paper, bits per pixel per channel (BPPC) measures on-disk storage: the Oodle Kraken-compressed size in bits of the
representation being evaluated, divided by the total number of pixel-channel samples across the texture set and its stored mip levels.
For our metadata-guided BC7 reconstruction pipeline, the package includes all data required for reconstruction, including feature grids,
multilayer perceptron (MLP) parameters, and BC7 metadata. The feature-grid ablation in Section~\ref{subsec:ablation-study} instead measures
the compressed neural representation without BC7 metadata, isolating the effects of the feature-grid hierarchy and TV regularization.

\begin{figure*}[t]
    \centering
    \includegraphics[width=\textwidth]{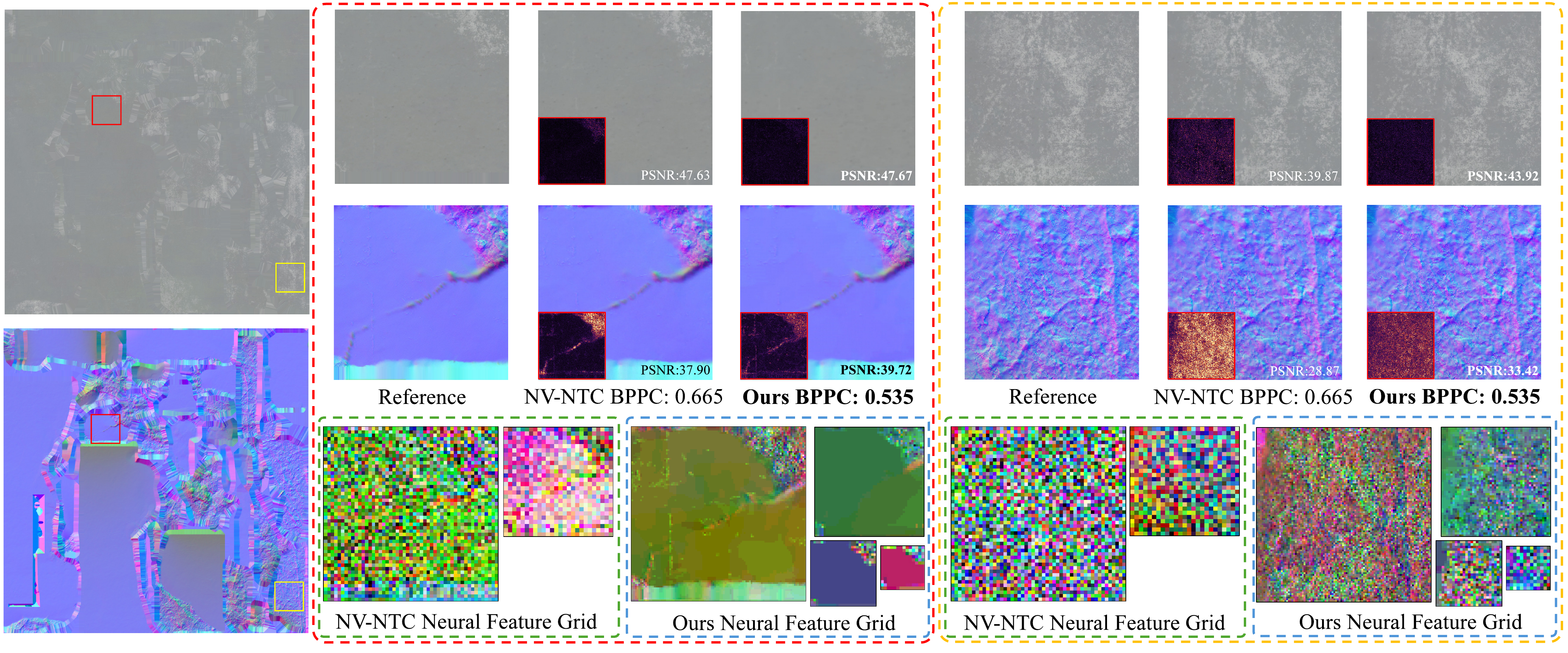}
    \caption{Reconstruction quality and learned feature grids of NV--NTC and our method. 
    Left: reference textures with two selected regions marked in red and yellow. For each region, 
    the upper panels compare reference crops with reconstructions from NV--NTC at 0.665 BPPC and our method at 0.535 BPPC. 
    Insets show reconstruction errors, and PSNR values are reported in dB. The lower panels visualize the corresponding neural feature grids 
    at their respective resolutions. Our method produces more spatially coherent latent features, particularly in the smoother region, 
    while achieving higher reconstruction PSNR at a lower bitrate in both examples.}
    \label{fig:method-detail}
\end{figure*}

\subsection{Overview of Neural Texture Compression}
\label{subsec:ntc-overview}

We build on NV--NTC~\cite{Vaidyanathan2023NTC}, which jointly represents a material-specific
texture set and its mip levels using quantized neural feature grids and a compact MLP. Let $T_k^l$ denote spatially aligned texture $k\in
\mathcal{K}$ at mip level $l\in\mathcal{L}$. The channels of all textures $\{T_k^l\}_{k\in\mathcal{K}}$ are concatenated into the reference
vector $\mathbf{t}(\mathbf{x},l)$ at normalized coordinate $\mathbf{x}\in[0,1]^2$. Each feature level $j\in\mathcal{J}$ contains a
high-resolution grid $G_j^{\mathrm{H}}$ and a low-resolution grid $G_j^{\mathrm{L}}$, allowing information to be shared across texture
channels and mip levels.

The mapping $\pi:\mathcal{L}\rightarrow\mathcal{J}$ assigns each mip level to a feature level. Let $Q$ denote quantization,
$\mathcal{S}(G,\mathbf{x})$ bilinear sampling of grid $G$ at $\mathbf{x}$, and $\theta$ the MLP parameters. The encoding
$\gamma(\mathbf{x},l)$ combines the tiled triangular-wave positional encoding from NV--NTC~\cite{Vaidyanathan2023NTC} (related to
encodings used in NeRF~\cite{Mildenhall2020NeRF} and neural radiance caching~\cite{Mueller2021NeuralRadianceCaching}) with a normalized
level-of-detail value derived from $l$. Thus, the mip level is explicitly provided to the MLP through $\gamma(\mathbf{x},l)$. NV--NTC
concatenates the sampled features and this encoding into the MLP input $\mathbf{z}(\mathbf{x},l)$; brackets in Eq.~\ref{eq:ntc-features}
denote concatenation. The quantized decoder $f_{Q(\theta)}$ then produces the predicted channel vector
$\hat{\mathbf{t}}(\mathbf{x},l)$:
\begin{equation}
    \mathbf{z}(\mathbf{x},l)=
    \left[
        \mathcal{S}\!\left(Q(G_{\pi(l)}^{\mathrm{H}}),\mathbf{x}\right),
        \mathcal{S}\!\left(Q(G_{\pi(l)}^{\mathrm{L}}),\mathbf{x}\right),
        \gamma(\mathbf{x},l)
    \right],
    \label{eq:ntc-features}
\end{equation}
\begin{equation}
    \hat{\mathbf{t}}(\mathbf{x},l)=f_{Q(\theta)}\!\left(\mathbf{z}(\mathbf{x},l)\right).
    \label{eq:ntc-decoding}
\end{equation}
Joint prediction exploits correlations among material channels, while the shared representation avoids an independent mip chain for each texture.

Feature values and decoder parameters are optimized per texture set with quantization-aware training~\cite{Jacob2018Quantization}. Given
a set $\Omega\subseteq[0,1]^2\times\mathcal{L}$ of sampled coordinate--mip-level pairs, let $\mathcal{C}$ index the concatenated material
channels and let $\omega_c$ be the weight for channel $c\in\mathcal{C}$. NV--NTC minimizes the channel-weighted reconstruction loss
\begin{equation}
    \mathcal{L}_{\mathrm{rec}}=
    \frac{1}{|\Omega|}
    \sum_{(\mathbf{x},l)\in\Omega}
    \sum_{c\in\mathcal{C}} \omega_c
    \left(
        \hat{t}_c(\mathbf{x},l)-t_c(\mathbf{x},l)
    \right)^2,
    \label{eq:ntc-reconstruction-loss}
\end{equation}
where $t_c(\mathbf{x},l)$ and $\hat{t}_c(\mathbf{x},l)$ are channel $c$ of the reference and predicted vectors, respectively, and
$|\Omega|$ is the number of sampled pairs. Quantization is simulated during training, applied explicitly near the end, and followed by
decoder refinement. The final representation consists of quantized feature grids, quantized MLP parameters, and compact metadata.

\subsection{Multiresolution Feature-Grid Hierarchy}

The NV--NTC representation~\cite{Vaidyanathan2023NTC} uses two feature grids at different spatial resolutions within each feature level. We extend this design
with a richer multiresolution hierarchy of neural feature grids, using bilinear interpolation to sample the latent features at each resolution. 
The positional encoding and normalized LOD input described in Section~\ref{subsec:ntc-overview} remain unchanged; this modification affects 
only the feature-grid structure. Specifically, let $G_j^{(r)}$ denote grid $r\in\{1,\ldots,R\}$ at feature level $j$, where the grids have
different spatial resolutions and $R=4$ in our final configuration. Using the notation from Section~\ref{subsec:ntc-overview}, our MLP input
and decoded texture values are
\begin{equation}
    \mathbf{z}_{\mathrm{ours}}(\mathbf{x},l)=
    \left[
        \mathcal{S}\!\left(Q(G_{\pi(l)}^{(1)}),\mathbf{x}\right),
        \ldots,
        \mathcal{S}\!\left(Q(G_{\pi(l)}^{(R)}),\mathbf{x}\right),
        \gamma(\mathbf{x},l)
    \right],
    \label{eq:multiresolution-features}
\end{equation}
\begin{equation}
    \hat{\mathbf{t}}(\mathbf{x},l)=
    f_{Q(\theta)}\!\left(\mathbf{z}_{\mathrm{ours}}(\mathbf{x},l)\right).
    \label{eq:multiresolution-decoding}
\end{equation}
Thus, at each query, our decoder receives latent features sampled from four grid resolutions rather than the two used in Eq.~\ref{eq:ntc-features}. 
Multiresolution feature encodings have also proved effective in neural graphics primitives~\cite{Mueller2022InstantNGP}. 
Although the grid resolutions are fixed, their feature values are jointly
optimized with the decoder, allowing the network to adaptively distribute texture information across the hierarchy according to its spatial
frequency. In particular, high-resolution grids provide the spatial capacity needed to represent sharp boundaries, fine structures, and
other high-frequency details, whereas low-resolution grids preferentially capture smooth variations and broader low-frequency appearance.
The decoder combines these complementary features during reconstruction, enabling the hierarchy to represent the full frequency range of
a texture set more effectively than the two-resolution design of NV--NTC. 


\subsection{TV-Regularized Feature Grids}
\label{subsec:tv-regularized-feature-grids}

To improve the lossless compressibility of the learned feature grids, we add reference-guided weighted total variation (TV)
regularization~\cite{Rudin1992TV}. For notational simplicity, in this subsection $j$ indexes individual feature grids across all feature
levels and spatial resolutions. Let $G_j\in\mathrm{R}^{H_j\times W_j\times C_j}$ denote feature grid $j$, and let $\mathcal{E}_{j,d}$ be
the set of grid locations $\mathbf{p}$ for which both $\mathbf{p}$ and $\mathbf{p}+\mathbf{e}_d$ lie within grid $j$, where
$d\in\{x,y\}$. We minimize the weighted anisotropic TV loss
\begin{equation}
\mathcal{L}_{\mathrm{TV}}=
\sum_j\sum_{d\in\{x,y\}}
\frac{\rho_d}{C_j|\mathcal{E}_{j,d}|}
\sum_{\mathbf{p}\in\mathcal{E}_{j,d}}
w_{j,d}(\mathbf{p})
\left\|G_j(\mathbf{p}+\mathbf{e}_d)-G_j(\mathbf{p})\right\|_1,
\label{eq:weighted-tv-loss}
\end{equation}
where $\mathbf{e}_d$ is a unit grid offset and $w_{j,d}$ is a fixed edge weight. We use $\rho_x=1.5$ and $\rho_y=0.8$;
the larger horizontal coefficient accounts for the row-wise storage of image pixels. The complete loss function is
$\mathcal{L}=\mathcal{L}_{\mathrm{rec}}+\lambda_{\mathrm{TV}}\mathcal{L}_{\mathrm{TV}}$. Setting every $w_{j,d}$ to one recovers
uniform anisotropic TV.

\begin{figure}[t]
    \centering
    \includegraphics[width=\linewidth]{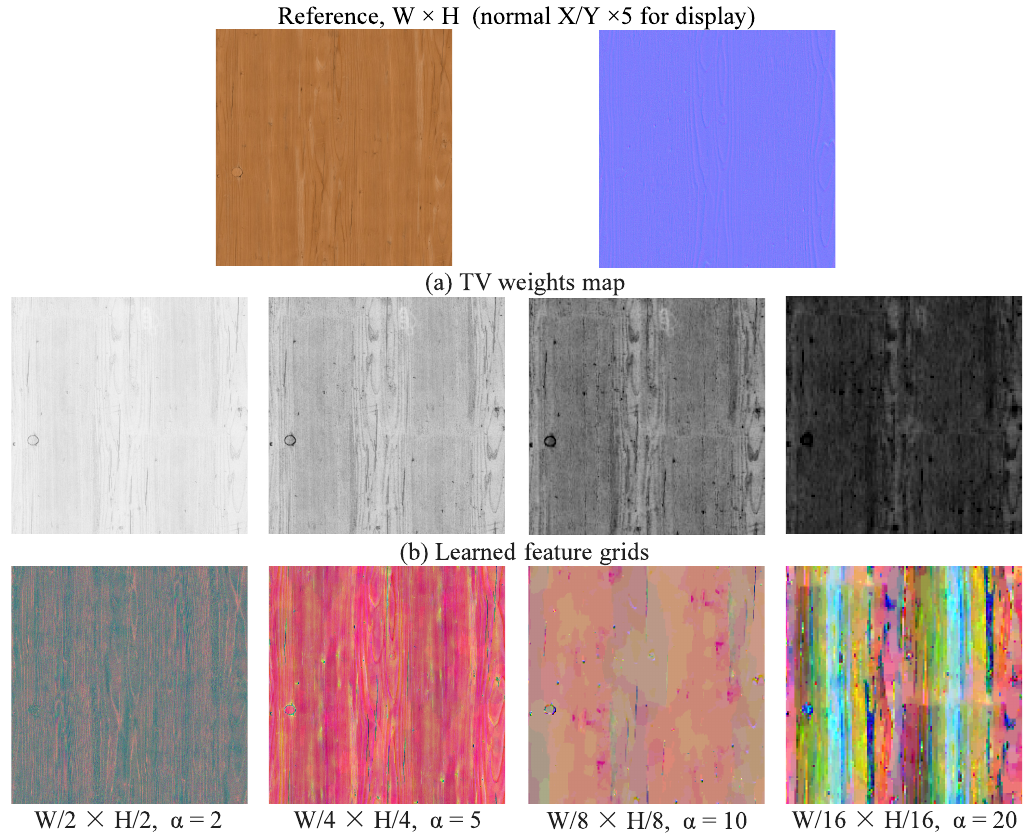}
\caption{Reference-guided TV weights and the resulting feature grids at different resolutions. Brighter regions indicate larger weights
    and therefore stronger smoothing. Weights decrease near reference edges.}
    \label{fig:method-tvloss}
\end{figure}

We derive $w_{j,d}$ from the reference texture set at mip level 0 before training and keep it fixed. Let
$\mathbf{I}(\mathbf{p})\in\mathrm{R}^{C}$ contain all reference channels at pixel $\mathbf{p}$. For each direction, we compute
the cross-channel gradient magnitude $g_d(\mathbf{p})$ and normalize it as
\begin{equation}
g_d(\mathbf{p})=
\sqrt{\sum_{c=1}^{C}\left(I_c(\mathbf{p}+\mathbf{e}_d)-I_c(\mathbf{p})\right)^2+\epsilon_g},
\label{eq:tv-reference-gradient}
\end{equation}
\begin{equation}
\bar{g}_d(\mathbf{p})=
\frac{g_d(\mathbf{p})}{\max_{\mathbf{q}}g_d(\mathbf{q})+\epsilon_n},
\label{eq:tv-normalized-gradient}
\end{equation}
where $\epsilon_g=10^{-12}$ and $\epsilon_n=10^{-8}$. We adaptively max-pool $\bar{g}_d$ to the resolution of $G_j$,
giving $a_{j,d}=\mathrm{AdaptiveMaxPool}_{H_j\times W_j}(\bar{g}_d)$. Each pooled value is the strongest reference gradient in
its corresponding region, so this operation preserves edge guidance when constructing weights for coarser grids. We then assign each
grid edge the weight
\begin{equation}
w_{j,d}(\mathbf{p})=
\exp\!\left[-\alpha_j
\max\!\left\{a_{j,d}(\mathbf{p}),a_{j,d}(\mathbf{p}+\mathbf{e}_d)\right\}\right].
\label{eq:tv-spatial-weight}
\end{equation}
The horizontal and vertical weight maps have sizes $H_j\times(W_j-1)$ and $(H_j-1)\times W_j$, respectively. Taking the maximum
of the two pooled gradients lowers the weight of any grid edge that touches a strong reference boundary. Thus, grid edges near strong 
reference boundaries receive weaker smoothing penalties, whereas those in smooth regions receive stronger penalties. The parameter $\alpha_j\geq0$ controls this edge
sensitivity; we use larger $\alpha_j$ values for coarser grids to relax smoothing more readily near texture boundaries represented in
those grids, as illustrated in Fig.~\ref{fig:method-tvloss}.

By promoting coherent latent values in smooth regions while relaxing smoothing near texture boundaries, the weighted TV loss
produces neural feature grids with more spatial redundancy (Fig.~\ref{fig:method-detail}). After quantization, we compress these grids with Oodle Kraken~\cite{OodleKraken},
which exploits this redundancy to improve their on-disk compression ratio.

\subsection{Metadata-Guided BC7 Reconstruction}
\label{subsec:metadata-guided-bc7}

Running a complete high-quality BC7 search during streaming is expensive because the encoder must evaluate the possible configurations
of every BC7 mode for each $4\times4$ block to find the optimal encoding. We therefore make these structural decisions offline. After training, we reconstruct 
each texture at all required mip levels and perform a single offline BC7 encoding pass. We then extract a compact 9-bit record for each block. 
For ordinary records, the upper three bits identify the BC7 mode, while the lower six bits store a mode-specific payload, including
partition, channel rotation, and index-selection fields where applicable~\cite{Microsoft2020BCn}. Zero is reserved for invalid metadata;
Mode 0 with partition 0 uses the escape value \texttt{0x1BF}, which is recognized before the mode and payload bits are interpreted.
The supplementary material details this encoding. Endpoint p-bits are selected during the later endpoint fit. The metadata maps are
compressed with Oodle Kraken, and their compressed size is included in the reported on-disk rate for metadata-guided BC7 reconstruction.

During streaming, the compressed feature grids and decoder parameters are restored before the neural decoder reconstructs the complete images.
Each $4\times4$ block becomes a task containing its original block position and structural record. Because different modes,
partitions, channel rotations, and index-selection configurations follow different encoding paths, arbitrary task order would cause warp
divergence. We therefore group tasks by their complete BC7 execution path and form full packets of 32 tasks from each group. Remainders
are merged within each mode and padded to warp boundaries. Full packets thus have a uniform execution path, whereas tail warps may
contain different partitions or rotations of the same mode. This reordering is performed on the CPU while preparing the streaming
workload and does not consume GPU encoding time.
The original position is retained so reordered blocks can be written to their correct locations.

With the structural fields fixed, the encoder instantiates the corresponding subsets and interpolation configuration, quantizes the
per-texel indices, and estimates the endpoints by least-squares fitting. The resulting endpoints, p-bits, and indices are then packed into
the 128-bit BC7 block.

This separation removes the repeated mode and partition search while task reordering limits divergence in the remaining fixed-mode work.
Consequently, this approach reduces GPU BC7 encoding time during streaming while preserving ordinary BC7 textures and the standard rendering and hardware-sampling path.

\section{Experiments}
\label{sec:experiments}

\subsection{Evaluation Datasets}
\label{subsec:evaluation-datasets}

We evaluate all methods on a comprehensive dataset of physically based rendering (PBR)~\cite{Pharr2023PBRT} material texture sets that
combines assets from a production game project with PBR materials from ambientCG~\cite{AmbientCGTextures}. For a consistent representation, the material properties of each asset are
packed into two four-channel textures, forming an eight-channel texture set. The project assets use this layout directly, while the separately
provided ambientCG maps are rearranged into the same layout. All evaluations operate on complete texture sets rather than independently
compressed images. Because training the reimplemented baselines is costly, the full comparisons in Sections~\ref{subsec:quantitative-results}
and~\ref{subsec:qualitative-results} use more than 30 texture sets drawn from the entire dataset.

\subsection{Compared Methods}
\label{subsec:compared-methods}

We compare our method with six representative texture-compression pipelines: \emph{Oodle Texture + Oodle Kraken}~\cite{OodleTexture,OodleKraken},
\emph{NV--NTC}~\cite{Vaidyanathan2023NTC}, \emph{NTBC}~\cite{Fujieda2024NTBC}, \emph{NBC}~\cite{Shi2025NBC},
\emph{NGTC}~\cite{Farhadzadeh2024NGTC}, and \emph{Image-GS}~\cite{Zhang2025ImageGS}.

In all subsequent experiments, NV--NTC and our method use MLPs with the same hidden-layer widths, $[64,48,32]$.
Unless otherwise specified, our method uses four eight-channel feature grids at resolutions $W/2\times H/2$, $W/4\times H/4$,
$W/8\times H/8$, and $W/16\times H/16$. The corresponding edge-sensitivity parameters are 2, 5, 10, and 20, respectively.
For the rate--distortion results in Section~\ref{subsec:quantitative-results}, we vary the weight of
$\mathcal{L}_{\mathrm{TV}}$ to control the regularization strength and thereby adjust the resulting BPPC.

Our method follows the NV--NTC design by jointly compressing each texture set across mip levels 0--3, which account for most of the
storage in a mip chain, using a single group of neural feature grids. For NV--NTC and Image-GS, we use the open-source implementations
released by the authors of the respective papers. Because public implementations of NTBC, NBC, and NGTC are unavailable, we reimplemented all three methods
in PyTorch~\cite{Paszke2019PyTorch} following their published architectures, training objectives, and optimization procedures. We vary the
spatial resolutions and channel counts of their neural feature grids to evaluate different BPPC values. Except in the ablation study, all reconstructed textures
are converted to BC7 before quality evaluation, so reconstruction-quality metrics describe the final GPU-ready BC7 textures rather than
intermediate floating-point outputs. Unless otherwise stated, all methods except the Oodle Texture baseline use metadata-guided BC7 encoding 
in the main rate--distortion comparisons, and their reported BPPC includes the compressed BC7 metadata. We adapt NTBC, which originally predicts
BC1 and BC4 blocks, to output BC7 blocks; because each block's mode and partition must still be known, it also stores
per-block BC7 metadata.

\begin{figure}[t]
    \centering
    \includegraphics[width=\linewidth]{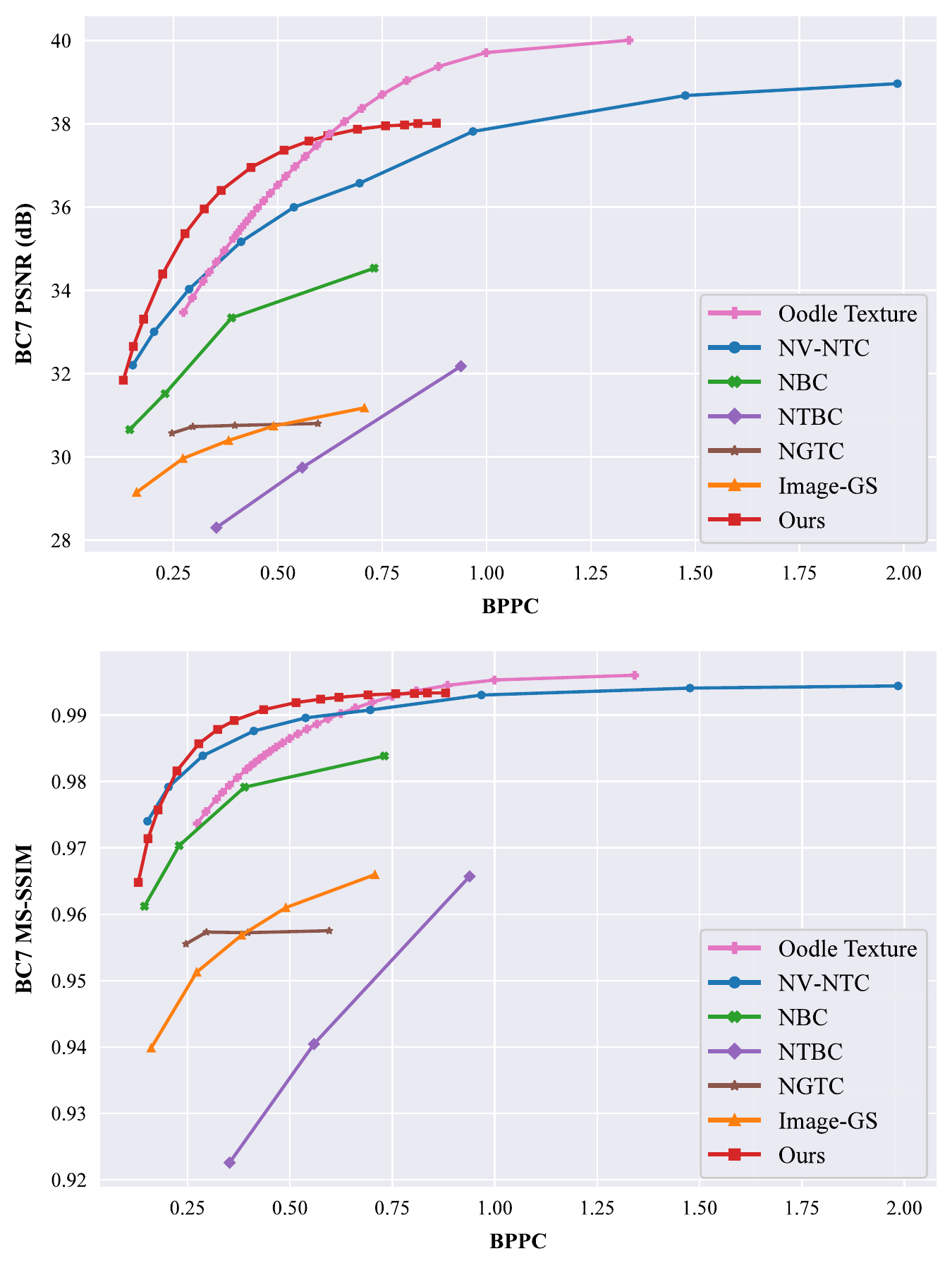}
    \caption{Rate--distortion comparison on the final BC7 textures, evaluated using PSNR (top) and MS-SSIM (bottom). 
    PSNR is measured over all eight channels of the two packed four-channel material textures. Both metrics are evaluated over mip levels
    0--3, with each mip level weighted in proportion to its pixel count. Higher values indicate better reconstruction quality for both metrics. Our method outperforms NV--NTC and the other learned baselines in both metrics over most of the bitrate range. 
    Relative to NV--NTC, it also extends the quality range over which neural compression requires fewer bits than Oodle Texture at 
    matched reconstruction quality.}
    \label{fig:experiments_quantitative}
\end{figure}

For storage accounting, the Oodle Texture + Oodle Kraken baseline is measured after jointly compressing all four mip levels, and its
rate--distortion curve is obtained by sweeping the Oodle Texture RDO level from 0 to 400. Image-GS and NTBC
are instead trained separately for each mip level, and their BPPC is computed from the aggregate storage of the four independently trained
levels. 


\begin{figure*}[t]
    \centering
    \includegraphics[width=\textwidth]{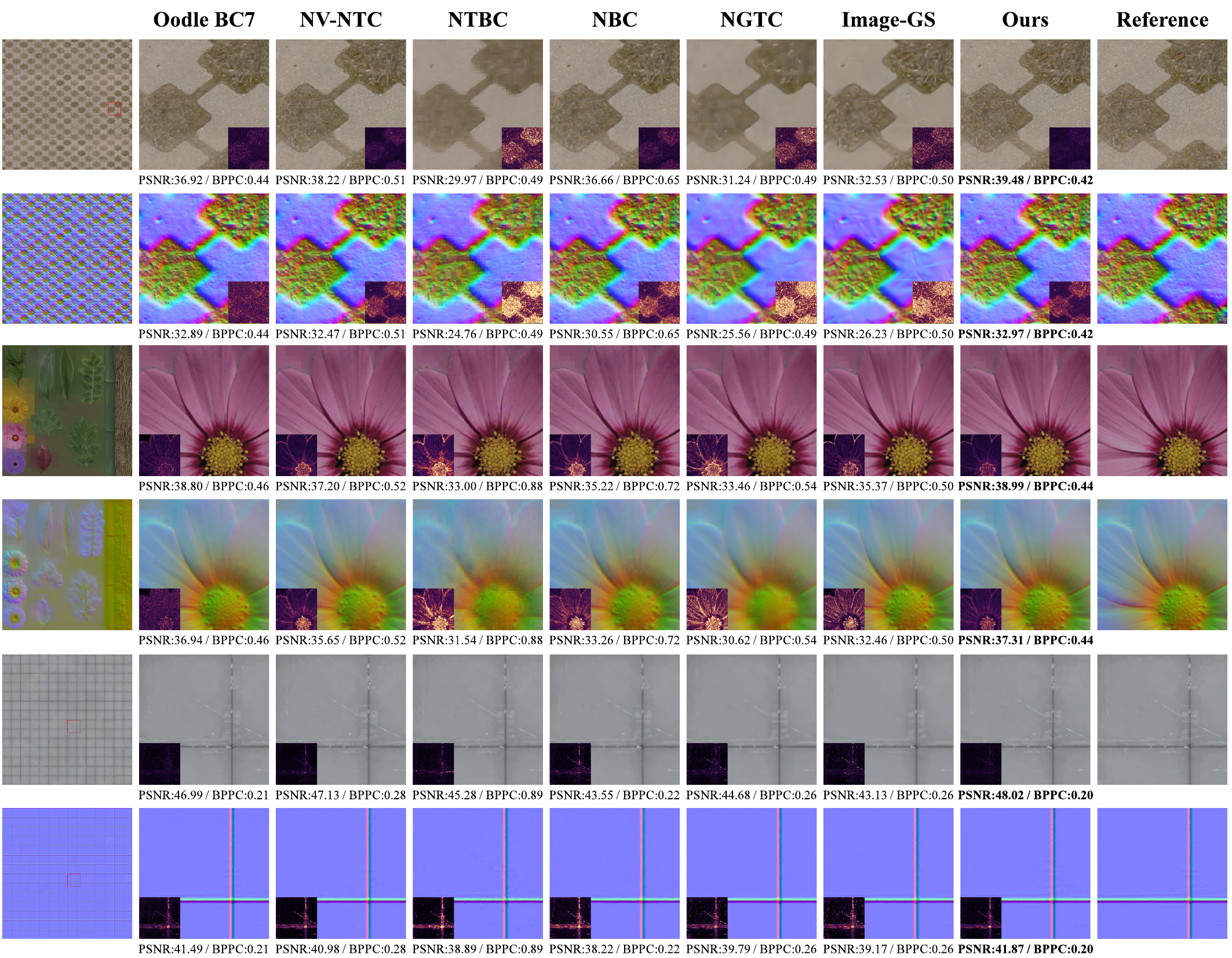}
    \caption{Comparison with previous neural texture compression methods and conventional baselines. 
    We compare Oodle BC7~\cite{OodleTexture,OodleKraken}, NV--NTC~\cite{Vaidyanathan2023NTC}, 
    NTBC~\cite{Fujieda2024NTBC}, NBC~\cite{Shi2025NBC}, NGTC~\cite{Farhadzadeh2024NGTC}, Image-GS~\cite{Zhang2025ImageGS}, 
    and our method using crops from the final BC7 reconstructions. Insets show per-pixel error maps relative 
    to the reference under a shared display scale for each case. PSNR is reported for each crop, 
    while BPPC is reported for the complete texture set. Package sizes are reported over four mip levels; 
    methods with per-mip training aggregate the storage of the representations trained independently for the four mip levels.
    Exact bitrate matching is impractical because the package sizes produced by different methods vary 
    substantially after Oodle Kraken. On the shown texture sets, our method achieves the best 
    reconstruction quality at the lowest BPPC. Per-mip results are provided in the supplementary material.}
    \label{fig:experiments_qualitative}
\end{figure*}

\subsection{Quantitative Results}
\label{subsec:quantitative-results}

Figure~\ref{fig:experiments_quantitative} compares the rate--distortion performance of all methods on our datasets, with quality evaluated
after BC7 conversion. We measure reconstruction quality using peak signal-to-noise ratio (PSNR)~\cite{HuynhThu2008PSNR} and multiscale structural similarity
(MS-SSIM)~\cite{Wang2003MSSSIM}. PSNR is measured jointly over the eight channels in the packed material representation. For each texture set, both metrics are evaluated over mip levels
0--3, with each mip level weighted by its pixel count.

Our method outperforms NV--NTC and the other learned baselines in both PSNR and MS-SSIM over most of the bitrate range, while
NV--NTC remains comparable at the lowest bitrates.

Relative to NV--NTC, our method also retains a compression advantage over Oodle Texture at higher reconstruction quality. NV--NTC achieves this advantage primarily at lower quality
levels, whereas our method remains to the left of the Oodle Texture curve over a wider quality range. The PSNR crossover with Oodle
Texture occurs near $0.62$ BPPC at approximately $37.7$ dB, while the MS-SSIM crossover occurs around $0.78$ BPPC at approximately $0.993$.
Thus, our method raises the quality at which neural texture compression can still use less storage than Oodle Texture, although Oodle
Texture remains more effective beyond these crossover points.

\begin{table}[t]
    \centering
    \caption{Storage, decoding and encoding times, and reconstruction quality for our method with and without BC7 metadata.
    The MLP and BC7 columns report neural decoding and BC7 encoding times, respectively, for mip level 0 of a complete set of two packed
    four-channel textures at the listed resolution; PSNR is also computed on mip level 0 only. ``Full'' denotes complete BC7 encoding without metadata, ``Fast-w/o reorder'' denotes metadata-guided
    BC7 encoding directly at each block's position in the texture, and ``Fast-reorder'' additionally applies BC7 task reordering. Results are averaged over 100 texture sets at 1K and 2K and 42 texture sets at 4K.
    Each resolution uses different texture assets, so BPPC and PSNR are not directly comparable across resolutions.}
    \label{tab:bc7-inference-performance}
    \small
    \setlength{\tabcolsep}{2pt}
    \begin{tabular}{@{}c l c c c c@{}}
        \hline
        \textbf{Res.} & \textbf{Enc.} & \textbf{BPPC} & \textbf{MLP (ms)} & \textbf{BC7 (ms)} & \textbf{PSNR (dB)} \\
        \hline
        1K & Full & 0.418 & 0.073 & 1.059 & 45.664 \\
        1K & Fast-w/o reorder & 0.454 & 0.073 & 0.073 & 45.052 \\
        1K & Fast-reorder & 0.454 & 0.073 & \textbf{0.025} & 45.052 \\
        \hline
        2K & Full & 0.600 & 0.301 & 3.813 & 42.037 \\
        2K & Fast-w/o reorder & 0.637 & 0.301 & 0.223 & 41.803 \\
        2K & Fast-reorder & 0.637 & 0.301 & \textbf{0.069} & 41.803 \\
        \hline
        4K & Full & 0.477 & 1.178 & 15.711 & 42.609 \\
        4K & Fast-w/o reorder & 0.513 & 1.178 & 0.902 & 42.351 \\
        4K & Fast-reorder & 0.513 & 1.178 & \textbf{0.409} & 42.351 \\
        \hline
    \end{tabular}
\end{table}

\subsection{Qualitative Results}
\label{subsec:qualitative-results}

Figure~\ref{fig:experiments_qualitative} compares crops from the final BC7 textures produced by all methods. Each example shows the same
spatial region in the two packed four-channel material textures, covering low-contrast color variation, thin geometric structures, sharp material
boundaries, and detailed normal-map features. The inset error maps measure per-pixel deviation from the reference and use a shared display
scale within each example, so their spatial error patterns can be compared directly across methods.
Our method obtains the highest crop PSNR in all six texture comparisons across the three examples while also using the lowest package BPPC in each texture set.
In the structured examples, it preserves faint surface marks, narrow seams, and sharp intersections with less localized error. In the
foliage example, it better retains petal boundaries and fine normal variation, where several competing representations introduce visible
smoothing or structured errors. Oodle Texture BC7 and NV--NTC remain competitive for some crops, but both require a larger package in
all three examples. The smaller packages therefore do not sacrifice the fine spatial features most susceptible to compression artifacts.

\subsection{Inference Performance}
\label{subsec:inference-performance}

We evaluate inference performance on an NVIDIA GeForce RTX 5070 Ti at three texture resolutions: 1K, 2K, and 4K. Results are averaged over 100 texture sets at each of the 1K and 2K resolutions
and 42 texture sets at 4K, with different assets at each resolution. We compare three deployment variants: complete BC7 encoding without stored metadata (Full), metadata-guided
BC7 encoding performed directly at each block's position in the texture (Fast-w/o reorder), and metadata-guided encoding
with the task reordering described in Section~\ref{subsec:metadata-guided-bc7} (Fast-reorder). Neural decoding uses the Vulkan
cooperative-vector execution path. We report MLP decoding and BC7 encoding times separately; timings and PSNR are measured per complete texture set at mip level 0 only
(Table~\ref{tab:bc7-inference-performance}). The BC7 times cover GPU encoding; because texture streaming
tolerates a latency of several frames, the CPU time that Fast-reorder spends on task reordering is not included.

\begin{figure}[t]
    \centering
    \includegraphics[width=\linewidth]{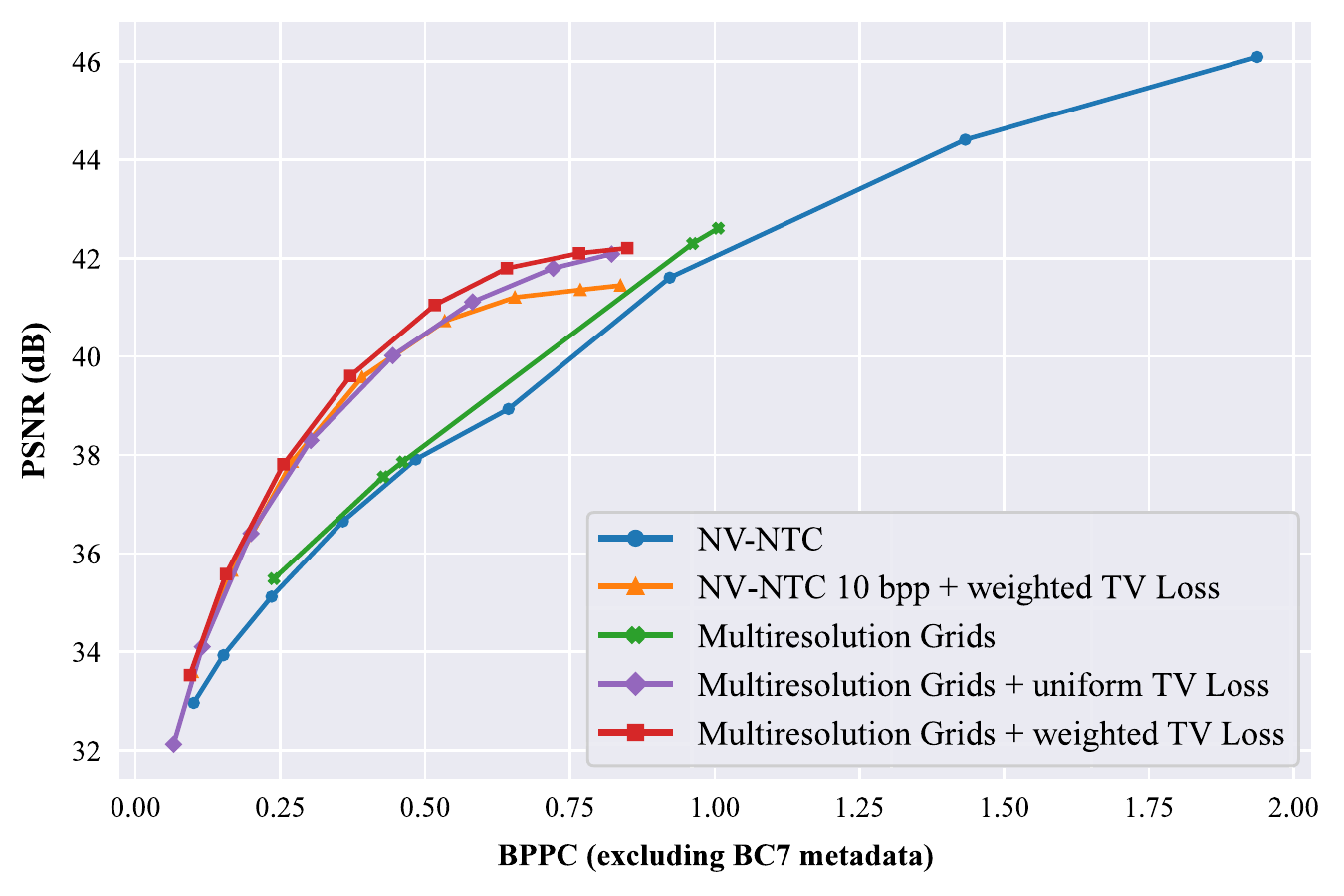}
    \caption{Rate--distortion ablation over 100 texture sets, comparing NV--NTC, NV--NTC with weighted TV, and the multiresolution 
    feature-grid variants without TV, with uniform TV, and with weighted TV. Quality is measured before BC7 conversion. BPPC accounts for
    the Kraken-compressed neural representation across mip levels 0--3, including feature grids and decoder parameters but excluding BC7
    metadata. In the legend, bpp denotes an NV--NTC compression preset, not measured BPPC. Weighted TV improves PSNR over uniform TV at comparable BPPC values.}
    \label{fig:experiments_ablation}
\end{figure}

\begin{figure*}[!t]
    \centering
    \includegraphics[width=\textwidth]{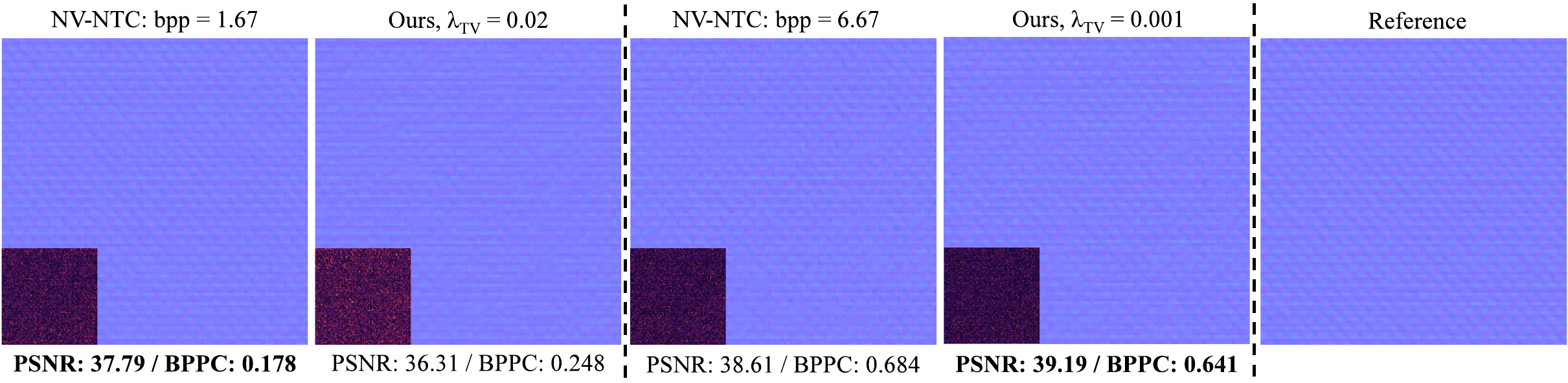}
    \caption{Effect of TV regularization on a high-frequency normal map. At a high compression ratio (left), a large TV regularization weight oversmooths 
    fine detail compared with NV--NTC. At a lower compression ratio (right), a smaller weight preserves more detail and improves reconstruction quality. 
    Insets show reconstruction errors; bpp denotes NV--NTC compression presets.}
    \label{fig:limitation}
\end{figure*}

Although the Fast variants incur a modest storage overhead and a small reduction in reconstruction quality, they substantially reduce BC7
encoding time. Across the three resolutions, Fast-reorder is approximately $38$--$55\times$ faster than full BC7 encoding, and
task reordering alone makes it $2.2$--$3.2\times$ faster than Fast-w/o reorder at the same PSNR by grouping blocks
with the same BC7 execution path into warps and thus reducing warp divergence. This reduction is
particularly relevant to real-time applications, where a game running at 60 frames per second has a frame budget of approximately $16.7$ ms.
Full BC7 encoding of a single 1K texture set takes approximately $1$ ms, which can consume a substantial fraction of that budget when
executed on the frame-critical path, whereas Fast-reorder requires only $0.025$ ms.

\subsection{Ablation Study}
\label{subsec:ablation-study}

We evaluate the contributions of the multiresolution feature-grid hierarchy and TV regularization on 100 texture sets. To isolate these
components from the additional distortion introduced by BC7 encoding, we measure reconstruction quality on the neural outputs before
BC7 conversion. For all variants in this ablation, BPPC measures the Oodle Kraken-compressed neural representation, including feature grids and decoder
parameters but excluding BC7 metadata.

The Multiresolution Grids variant uses
five four-grid resolution configurations: $[1/2,1/4,1/6,1/12]$, $[1/2,1/4,1/8,1/16]$,
$[1/3,1/6,1/8,1/16]$, $[1/3,1/6,1/12,1/24]$, and $[1/4,1/8,1/16,1/32]$, where each entry specifies the grid resolution as a fraction of the 
original texture's width and height. All grids in the multiresolution variants have eight channels.
The Multiresolution Grids + uniform TV and Multiresolution Grids + weighted TV variants fix the resolution configuration to
$[1/2,1/4,1/8,1/16]$ and each vary the overall TV loss coefficient $\lambda_{\mathrm{TV}}$ from $10^{-4}$ to $0.5$ to obtain different BPPC values.
The NV--NTC 10 bpp + weighted TV variant fixes NV--NTC at its 10 bpp compression preset and likewise varies $\lambda_{\mathrm{TV}}$.
Uniform TV sets $w_{j,d}(\mathbf{p})=1$ for all valid grid differences in Eq.~\ref{eq:weighted-tv-loss}, whereas weighted TV uses the reference-guided directional weights proposed in Section~\ref{subsec:tv-regularized-feature-grids} and defined in Eq.~\ref{eq:tv-spatial-weight}.
As shown in Fig.~\ref{fig:experiments_ablation}, replacing the NV--NTC feature grids with our
multiresolution hierarchy, without any TV regularization, yields a modest PSNR improvement at comparable compressed bitrates. By distributing features 
across multiple spatial scales, the hierarchy improves reconstruction quality at a given storage budget, while its effect on improving the compression ratio is modest when used alone.

We also examine the effect of TV regularization, which provides the larger gain in compression ratio by encouraging spatial coherence in the neural feature
grids, making their quantized values more amenable to lossless byte compression. Adding TV regularization substantially reduces on-disk storage at
comparable reconstruction quality, as reflected by the shift toward lower BPPC in Fig.~\ref{fig:experiments_ablation}. Our experiments
across 100 texture sets further show that weighted TV offers a better rate--distortion trade-off than uniform TV, with higher PSNR
across most of the overlapping BPPC range. Its reference-guided weights relax smoothness constraints near texture boundaries while encouraging
compressible features in low-frequency regions. Thus, the multiresolution hierarchy primarily enhances reconstruction fidelity, while TV
regularization supplies the main improvement in feature-grid compressibility.

\section{Limitations}
\label{sec:limitations}

Because our representation builds on NV--NTC~\cite{Vaidyanathan2023NTC}, it remains difficult to represent dense high-frequency detail at low
bitrates. Such textures offer little spatial redundancy. Although weighted TV regularization improves feature-grid compressibility, a large
TV loss weight makes neighboring features too similar and may oversmooth fine texture and normal-map details.

Figure~\ref{fig:limitation} illustrates this trade-off on a high-frequency normal map. At the high-compression operating point,
$\lambda_{\mathrm{TV}}=0.02$ oversmooths the reconstruction, reaching $36.31$ dB at $0.248$ BPPC, compared with NV--NTC's $37.79$ dB at
$0.178$ BPPC. At the lower-compression point, $\lambda_{\mathrm{TV}}=0.001$ preserves more detail and yields $39.19$ dB at $0.641$ BPPC,
improving on NV--NTC's $38.61$ dB at $0.684$ BPPC. An appropriate TV regularization weight therefore depends on the texture content and target bitrate.

\section{Future Work}
\label{sec:future-work}

Although metadata-guided encoding substantially reduces the cost of producing BC7 textures, it still requires additional metadata storage
and a separate encoding stage after neural texture reconstruction. In our measurements, this stage takes approximately one-quarter to one-third
of the MLP decoding time (Table~\ref{tab:bc7-inference-performance}). Motivated by the production approach of reconstructing higher-resolution
textures during streaming and directly producing BC7 output~\cite{Zhou2023NeuralUpsampling}, we plan to investigate learning the BC7
representation directly with the MLP, so that the decoder predicts valid BC7 blocks instead of reconstructing complete texture sets for 
subsequent BC7 encoding. This would reduce the need for separately stored metadata and further decrease the end-to-end decoding cost.

\section{Conclusion}
\label{sec:conclusion}

We presented a neural texture compression approach that reduces on-disk storage requirements by making learned feature grids more amenable
to lossless byte compression. Combining a multiresolution feature-grid hierarchy with weighted TV regularization reduces the package size
after Oodle Kraken compression for a given reconstruction quality. Metadata-guided BC7
encoding and task reordering further reduce the cost of producing GPU-ready textures during streaming. Experiments on the evaluated PBR texture 
sets show that our method improves rate--distortion performance over NV--NTC and extends the reconstruction-quality range over which neural compression 
uses less storage than Oodle Texture. Ablation studies confirm the complementary benefits of the multiresolution feature-grid hierarchy and weighted TV regularization.
Compared with NV--NTC, our method improves feature-grid compressibility by exploiting redundancy in smooth regions, although preserving dense high-frequency detail remains challenging at low bitrates.
Further improving this balance and directly producing BC7 blocks with competitive reconstruction quality are promising directions toward more efficient and practical neural texture compression.

\bibliographystyle{eg-alpha-doi}
\bibliography{main}
\end{document}


\maketitle
\section{Metadata-Guided Fast BC7 Encoding}
\label{sec:supp-fast_bc7}
We describe a metadata-guided task-queue path for encoding neurally reconstructed textures into the BC7 format~\cite{MicrosoftBC7Format}.
This path corresponds to Fast-reorder in Table~1 of the main paper. Fast-w/o reorder uses the same fixed-structure block encoder but
encodes each block directly at its position in the texture, without the task reordering of Algorithm~\ref{alg:supp-queue}.
Our BC7 encoding algorithm is
adapted from the open-source BC7 encoding implementation in NVIDIA's RTX Neural Texture Compression (RTXNTC)
project~\cite{NVIDIARTXNTC}. The runtime pipeline comprises CPU task reordering and GPU encoding with a fixed BC7 structure. Metadata fixes the mode, partition, and applicable channel-rotation
and index-selection fields; endpoints, p-bits, and texel indices are recomputed from the reconstructed textures. Thus, the output is
a valid BC7 texture but need not be bitwise identical to the offline encoder output.

The neural representation and metadata are restored from the package. The CPU constructs task queues from the metadata, while neural
decoding produces the texture images on the GPU. BC7 encoding requires both the queues and the reconstructed images. We describe queue
construction and GPU block encoding separately below.

For each block, an ordinary metadata record contains three mode bits and six payload bits. The payload stores the partition for Modes
0--3 and 7, the rotation and index-selection bit for Mode 4, the rotation for Mode 5, and no structural choice for Mode 6.
Zero is reserved for invalid metadata, and Mode 0 with partition 0 is represented by the escape value \texttt{0x1BF}. This escape value
must be recognized before interpreting the mode and payload bits; it does not represent Mode 6, despite its bit pattern. The value is
reserved and must not be emitted as an alternative representation of Mode 6. In the pseudocode, \texttt{ExecutionKey} maps zero to the
invalid bucket and otherwise uses \texttt{DecodeRecord9} to determine the execution path. \texttt{DecodeRecord9} maps \texttt{0x1BF} to
Mode 0 with partition 0 and decodes ordinary records from their mode and applicable payload fields. Unused payload bits do not contribute
to the bucket key. Records are packed into 9-bit streams before lossless compression; expanded runtime tasks are not stored in the package.

\subsection{BC7 Task Reordering}
Algorithm~\ref{alg:supp-queue} reorders tasks for the complete texture set across all stored mip levels. Each set consists of two
packed four-channel material textures. At each mip level, the algorithm groups the blocks of each texture
independently and concatenates the resulting queues into a joint dispatch queue. Texture identity is retained for input selection and
output placement.
Within each texture, tasks are grouped by execution path. The bucket key is $(m,p)$ for partitioned modes, $(4,r,h)$ for Mode 4,
$(5,r)$ for Mode 5, and $(6)$ for Mode 6, where $m$, $p$, $r$, and $h$ denote mode, partition, rotation, and index selection. There are
285 valid execution buckets and one invalid-metadata bucket: Modes 0--7 contribute 16, 64, 64, 64, 8, 4, 1, and 64 valid paths,
respectively. The escape record is assigned to the existing Mode 0, partition 0 bucket and does not create an additional path.

Tasks are collected in raster order within each bucket. Full packets contain 32 tasks from the same execution bucket. The remainders
of buckets belonging to the same mode are concatenated in bucket order and padded to a multiple of 32 tasks. These tails are placed
first, followed by the full packets in round-robin bucket order. Thus, the final queue does not preserve the original raster order
across the tail and full-packet portions of a bucket. Full packets have a uniform execution path, whereas a tail warp may contain
different partitions or rotations of the same mode. Mode transitions and texture boundaries remain warp-aligned. This reduces
divergence without padding every partition bucket separately.

\begin{lstlisting}[style=pseudocode,caption={Task reordering for a complete texture set across mip levels.},label={alg:supp-queue}]
function BuildTextureSetQueues(M):
    for each mip level l:
        Q[l] = empty list
        for each texture t:
            T = BuildQueue(M[t,l])
            AttachTextureIdentity(T,t)
            Append(Q[l],T)
        end
    end
    return Q
end

function BuildQueue(M):
    buckets = empty lists in mode/key order
    for each block b in raster order:
        key = ExecutionKey(M[b])
        buckets[key].append((b.xy, M[b]))
    end
    for each bucket k:
        n = 32 * floor(Size(buckets[k]) / 32)
        full[k] = Split32(buckets[k][0:n])
        tail[k] = buckets[k][n:]
    end
    Q = empty list
    for each group g in ModesThenInvalid:
        for each bucket k belonging to g:
            Append(Q, tail[k])
        end
        PadToMultiple(Q, 32, InvalidPosition)
    end
    for round = 0 to MaxPacketCount(full)-1:
        for each bucket k in bucket order:
            if round < Size(full[k]):
                Append(Q, full[k][round])
            end
        end
    end
    return Q
end
\end{lstlisting}

\subsection{BC7 Fast Encoding}
Given the reconstructed images $I$ and the reordered queues $Q$ from Algorithm~\ref{alg:supp-queue},
Algorithm~\ref{alg:supp-pipeline} encodes the texture set on the GPU, processing one joint texture queue per mip level.

\begin{lstlisting}[style=pseudocode,caption={Fast BC7 encoding of a texture set using reordered tasks.},label={alg:supp-pipeline}]
function EncodeTextureSet(I,Q):
    for each mip level l:
        N = Size(Q[l])
        if N == 0: continue
        groups = ceil(N / 128)
        parallel for tid = 0 to 128*groups-1:
            if tid >= N: continue
            q = Q[l][tid]
            if q is padding: continue
            if q.record == 0:
                B[q.texture,l,q.xy] = ErrorBlock
            else:
                s = DecodeRecord9(q.record)
                P = LoadBlock(I[q.texture,l],q.xy)
                B[q.texture,l,q.xy] = FastBlock(P,s)
            end
        end
    end
    return B
end
\end{lstlisting}

Each task retains its original block coordinates and texture identity. A GPU thread encodes one $4\times4$ block and writes the resulting
128 bits to the original spatial location. Padding tasks carry an invalid position and return immediately; invalid metadata instead
produces the implementation's diagnostic block. The paired-texture path combines the queues of both four-channel textures into one
dispatch per mip level and uses 128 threads per threadgroup. Algorithm~\ref{alg:supp-pipeline} makes the dispatch bounds explicit: the thread count is rounded up to a
multiple of 128, and threads beyond the task count exit before accessing the queue. Empty queues require no dispatch. The decoded
image values supplied to the block encoder are normalized channel values.

\subsubsection{Fixed-Structure Block Encoding}
Algorithm~\ref{alg:supp-block} performs endpoint fitting and bit packing without searching over alternate structures. Modes 0 and 2
fit three RGB subsets; Modes 1 and 3 fit two RGB subsets; Mode 7 fits two RGBA subsets; Mode 6 fits one RGBA subset. Modes 4 and 5 first
apply the stored channel rotation, then fit RGB and scalar alpha independently with their specified index precisions. Mode 4 uses its
stored index-selection bit to assign the 2-bit and 3-bit streams to color and alpha.

Endpoint initialization uses per-component minima and maxima, with the encoder's covariance-based component swaps for RGB/RGBA axes.
After refinement, endpoints are quantized to the mode's precision. Where required, p-bits are recomputed using the implementation's
shared-LSB rules: Mode 1 shares a p-bit across the two RGB endpoints of a subset; Modes 0, 3, 6, and 7 use endpoint p-bits. RGBA
quantization additionally handles alpha extrema. Modes 2, 4, and 5 do not use p-bits.

In Algorithm~\ref{alg:supp-block}, \texttt{q0} and \texttt{q1} denote complete quantized endpoint states after \texttt{ApplyPBitRules},
including any associated p-bits. \texttt{ExpandTo8Bit} uses these final states. Swapping endpoints also swaps their endpoint-specific
p-bits; the shared p-bit in Mode 1 remains unchanged. For Modes 4 and 5, a swap affects only the channels of the current fitting stream.
These are abstract helper conventions, not a specification of the implementation's internal data layout.

\begin{lstlisting}[style=pseudocode,caption={GPU encoding of one block with fixed metadata.},label={alg:supp-block}]
function FastBlock(P, s):
    if s.mode in {4,5}:
        P = RotateChannels(P, s.rotation)
    end
    groups = SubsetsAndStreams(P, s)
    for each fitting group g in groups:
        e0, e1 = ComponentMinMax(g.pixels)
        if g has multiple channels:
            e0, e1 = OrientAxis(g.pixels,e0,e1)
        end
        e0, e1 = FitEndpoints(g,e0,e1)
        q0, q1 = QuantizeForMode(e0,e1,s)
        q0, q1 = ApplyPBitRules(q0,q1,e0,e1,s)
        v0, v1 = ExpandTo8Bit(q0,q1,s) / 255
        indices = ProjectAndQuantize(
            g.pixels, v0, v1, g.indexBits)
        if AnchorMSB(indices,g.anchor) == 1:
            Swap(q0,q1)
            indices = MaxIndex(g) - indices
        end
        SaveGroup(g.subset,g.stream,q0,q1,indices)
    end
    return Pack128(s, all saved groups)
end
\end{lstlisting}

Final indices are obtained by projection onto the quantized and expanded endpoint axis, using the mode-specific index quantizer.
BC7 omits the most significant index bit at each anchor. When that bit would be one, the encoder swaps the corresponding endpoints
and complements the indices, preserving the reconstructed values while satisfying the anchor constraint. Packing writes the unary mode
prefix, structural fields, endpoint fields, p-bits where applicable, and index streams in BC7-specified order. Fixed-mode encoding skips
the candidate-error comparisons needed by a full mode/partition search.

\subsubsection{Endpoint Refinement}
Algorithm~\ref{alg:supp-fit} expands the fitting step. Each group contains one subset and one interpolation stream, with pixels
$x_i\in[0,1]^C$ and $k$ index bits. The implementation performs at most two rounds of alternating projected-index assignment and
least-squares endpoint updates. For quantized indices $q_i$, the fitting weights are $\beta_i=q_i/(2^k-1)$ and $a_i=1-\beta_i$.
These fitting weights use uniform index fractions; final BC7 reconstruction follows the format's interpolation rules.

\begin{lstlisting}[style=pseudocode,caption={Two-round endpoint refinement for one fitting group.},label={alg:supp-fit}]
function FitEndpoints(g,e0,e1):
    L = 2^(g.indexBits) - 1
    repeat at most 2 times:
        d = e1 - e0
        inv = 1/dot(d,d) if dot(d,d)>0 else 0
        for each pixel x[i] in g:
            t = clamp(dot(x[i]-e0,d)*inv,0,1)
            q[i] = round(t*L)
            beta[i] = q[i]/L
            a[i] = 1-beta[i]
        end
        A = sum(a[i]^2)
        B = sum(a[i]*beta[i])
        C = sum(beta[i]^2)
        U = sum(a[i]*x[i])
        V = sum(beta[i]*x[i])
        D = A*C-B*B
        if abs(D) <= 0.0001: break
        u = clamp((C*U-B*V)/D,0,1)
        v = clamp((A*V-B*U)/D,0,1)
        e0 = PreserveExtrema(e0,u)
        e1 = PreserveExtrema(e1,v)
    end
    return e0,e1
end
\end{lstlisting}

Here, \texttt{PreserveExtrema(old,new)} retains each old endpoint component that is exactly zero or one and uses the new value otherwise.
A nearly singular $2\times2$ system terminates refinement and retains the current endpoints. Endpoint fitting and its accumulations use
FP32; the paired task-queue shader can keep source pixels in FP16 to reduce register pressure.

Mode-specific bit-field packing and lookup tables are represented by helper operations in the pseudocode. \texttt{SaveGroup} retains
the subset and interpolation-stream identity with the quantized endpoints and indices. \texttt{Pack128} uses these identities to emit
fields in the BC7-defined order and omit each anchor's index MSB. For Mode 4, it uses the stored index-selection bit to map the logical
RGB and alpha streams to the physical 2-bit and 3-bit index streams.

\section{Results Across Mip Levels}
\label{sec:supp-mip-results}

\begin{figure*}[!t]
    \centering
    \includegraphics[width=1\textwidth]{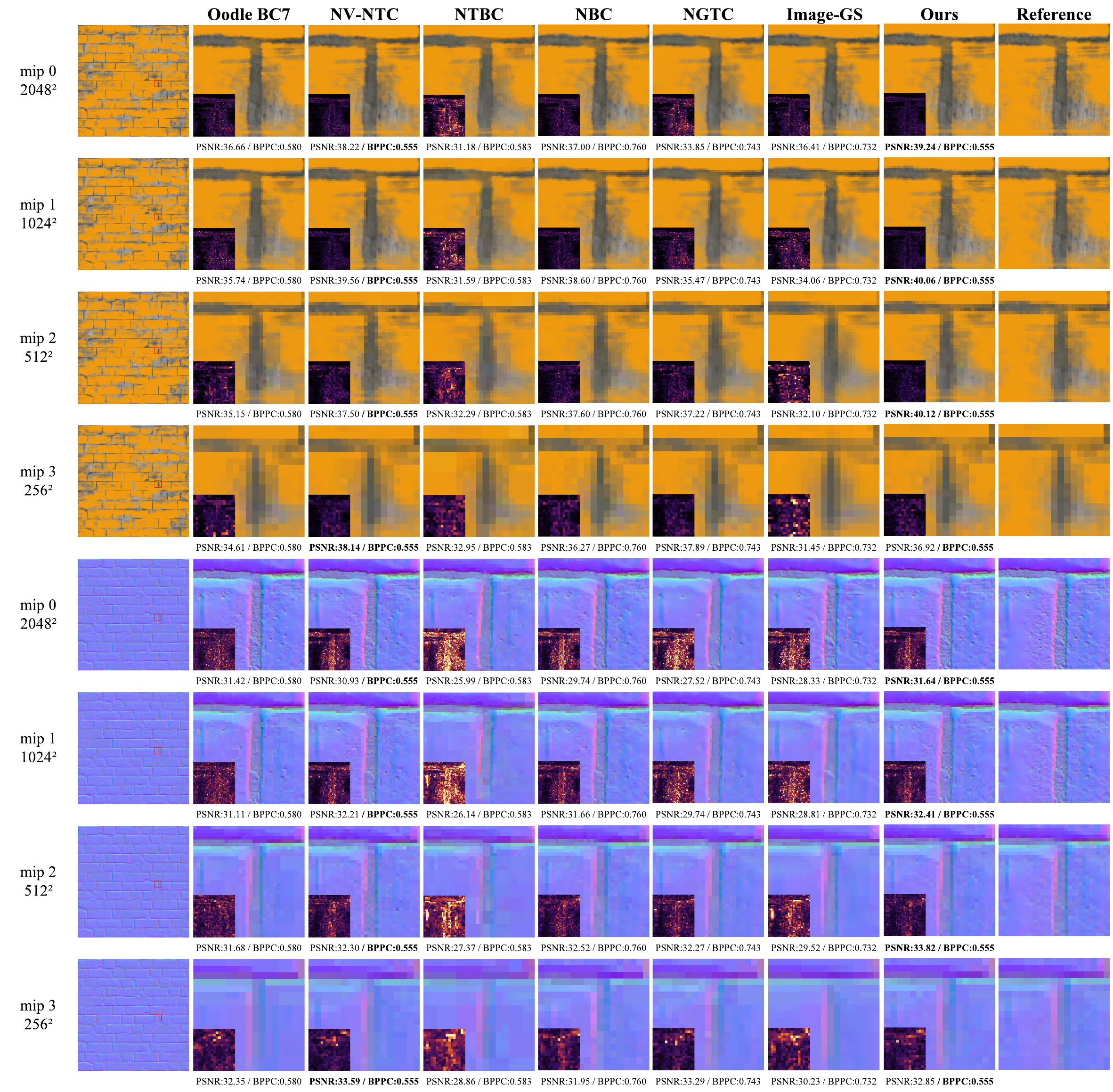}
    \caption{Comparison of Oodle BC7, NV--NTC, NTBC, NBC, NGTC, Image-GS, and our method on the PaintedBricks002 texture set from
    ambientCG over mip levels 0--3. Rows show the two packed four-channel material textures at resolutions from $2048^2$ to $256^2$; the upper four
    rows show the first texture and the lower four rows show the second. PSNR is reported
    separately for each displayed texture and mip level, while BPPC is computed for the complete texture set over all four mip levels.
    All reconstructed textures are evaluated in their final BC7 representation; the reference is shown without BC7 conversion.}
    \label{fig:supp-painted-bricks-mips}
\end{figure*}

\begin{figure*}[!t]
    \centering
    \includegraphics[width=1\textwidth]{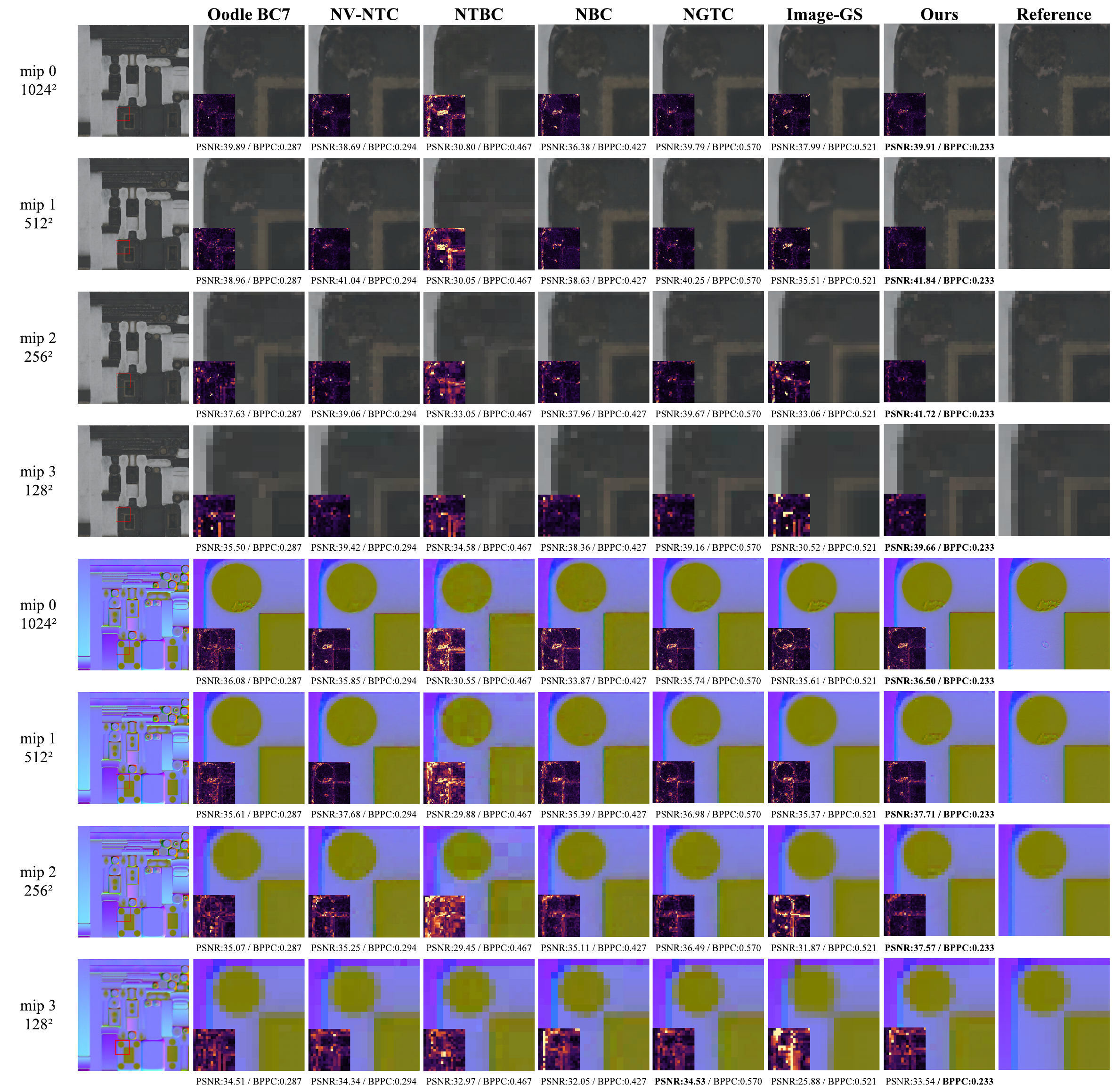}
    \caption{Comparison of Oodle BC7, NV--NTC, NTBC, NBC, NGTC, Image-GS, and our method on an architectural pillar texture set over
    mip levels 0--3. Rows show the two packed four-channel material textures at resolutions from $1024^2$ to $128^2$; the upper four rows show the
    first texture and the lower four rows show the second. PSNR is reported separately for
    each displayed texture and mip level, while BPPC is computed for the complete texture set over all four mip levels.
    All reconstructed textures are evaluated in their final BC7 representation; the reference is shown without BC7 conversion.}
    \label{fig:supp-pillar-mips}
\end{figure*}

We provide experimental results over mip levels 0--3 for two representative materials. Figure~\ref{fig:supp-painted-bricks-mips}
reports the results for PaintedBricks002, while Figure~\ref{fig:supp-pillar-mips} shows the results for an architectural pillar material.
Each figure shows the two packed four-channel material textures at all four mip levels. Quality is reported separately for each displayed
texture and mip level, while BPPC accounts for the complete texture set over mip levels 0--3. Storage accounting follows the main paper:
BPPC includes the compressed BC7 metadata for metadata-guided methods, unlike the metadata-free feature-grid ablation.

At mip level 3 in Fig.~\ref{fig:supp-painted-bricks-mips}, our method yields lower PSNR than NV--NTC for both four-channel textures:
36.92 vs. 38.14 dB and 32.85 vs. 33.59 dB. For the pillar material in Fig.~\ref{fig:supp-pillar-mips}, our method also yields slightly
lower PSNR for one of the two four-channel textures at mip level 3 (33.54 vs. 34.34 dB).
This difference arises primarily from NV--NTC's feature-grid allocation. When the resolution of mip level 3 falls below that of the
lower-resolution grid in its first feature-grid pair, NV--NTC uses an additional pair of lower-resolution neural feature grids to
encode mip level 3 separately. This dedicated representation gives NV--NTC a PSNR advantage at mip level 3 in these cases. Our method,
in contrast, jointly represents mip levels 0--3 with a single group of feature grids. Although its mip-level-3 PSNR is lower in these
examples, our method still achieves higher reconstruction quality than NV--NTC at matched compression ratios when evaluated over the
complete texture set across all four mip levels. Overall quality comparisons follow the main paper's protocol, weighting mip levels
0--3 in proportion to their pixel counts.

\bibliographystyle{eg-alpha-doi}
\bibliography{supplement/references}